\documentclass[aps,pra,11pt,superscriptaddress]{revtex4-2}

\usepackage{amsmath,amssymb,amsfonts}
\usepackage{graphicx}
\usepackage{dcolumn}
\usepackage{bm}
\usepackage{hyperref}
\usepackage{xcolor}
\usepackage{amsthm}
\usepackage{subcaption}

\newcommand{\ket}[1]{\left|#1\right\rangle}
\newcommand{\bra}[1]{\left\langle#1\right|}
\newcommand{\braket}[2]{\left\langle#1\middle|#2\right\rangle}
\newcommand{\expect}[1]{\left\langle #1 \right\rangle}

\newcommand{\QSL}{\tau_{\text{QSL}}}

\newtheorem{proposition}{Prop.}[section]

\begin{document}

\title{Quantum speed limits for  chiral quantum walks on circulant graphs}
\author{Leo Gentilomo}
\affiliation{Dipartimento di Fisica ``Aldo Pontremoli'', Università degli Studi di Milano, I-20133 Milano, Italy}
\affiliation{Dipartimento di Fisica,
Università degli Studi di Trieste, I-34127 Trieste, Italy}

\author{Matteo G. A. Paris}
\affiliation{Dipartimento di Fisica ``Aldo Pontremoli'', Università degli Studi di Milano, I-20133 Milano, Italy}
\affiliation{INFN, Sezione di Milano, I-20133 Milano, Italy}

\date{\today}

\begin{abstract}
We investigate orthogonalization quantum speed limits for continuous-time chiral quantum walks on circulant graphs. For arbitrary pure initial states, we express the Mandelstam–Tamm and Margolus–Levitin bounds in terms of coherences and ground-state energy, making explicit their dependence on hopping phases and graph connectivity. We also establish a symmetry-sector embedding that transfers the dynamics of smaller circulant systems to larger ones. For ring graphs, we analyze localized states and equal-weight superpositions of two energy eigenspaces, including opposite-momentum states whose energy splitting is controlled by the chiral phase. These examples distinguish saturation of a state’s own speed limit from minimization of the orthogonalization time over initial states. We then consider next-nearest-neighbor couplings, which introduce additional loops in the graph, and phase dependence in the dynamics. To assess saturation, we evaluate the departure probability at the quantum speed-limit time. Our results clarify how chirality affects the bound and its attainability, and why phase dependence of the survival dynamics need not be reflected in the bound itself.
\end{abstract}

\maketitle

\section{Introduction}
\label{sec:intro}
Continuous-time quantum walks (CTQWs) \cite{mulken_review_CTQW} are versatile models that have emerged over the past two decades to describe free evolution of particles, or excitations, on a discrete structure. They are part of a wider family named Quantum Walks (QWs)\cite{portugal_book}, which also includes their discrete-time version (DTQWs)-\cite{review_DTQW_1,review_DTQW_2}, where the event that generates the particle's step dynamics is itself quantum in nature. Since evolution in these systems is driven by superposition and interference, the phenomenology associated with QWs differs significantly from their classical counterparts known as Random Walks (RWs), differences that can be rigorously quantified \cite{Q-C_distance_1,Q-C_distance_2}. Interest in CTQWs stems primarily from their applications—such as universal quantum computation \cite{childs_universal_QC}, problems involving quantum transport \cite{mulken_Qtransport,bougroura_Qtransport}, search algorithms \cite{childs_searching_Al,chakraborty_searching_Al} and quantum state transfer \cite{tamascelli_QSTransfer,todtli_QSTransfer}—as well as from the tangible possibility of implementing such systems \cite{du_experimental_CTQW,perets_experimental_CTQW,benedetti_experimental_CTQW}. 

In CTQWs, unitary evolution is generally identified by associating the dynamics generator with the topology of the underlying graph\cite{farhi_first_CTQW}, typically via its adjacency or Laplacian matrix $H\propto L,A$. But more precisely, the problem of consistently associating an Hamiltonian $H$ to the graph topology is, in general, a rather delicate issue \cite{Tesi_Frigerio}-\cite{frigerio_olivares_paris}. Indeed, recently has emerged the possibility of adding phase factors to the off-diagonal elements of $H$, which can be interpreted as the 
effect of gauge fields \cite{frigerio_olivares_paris}, or Floquet engineering \cite{PhysRevA.103.042219}, and which introduce new degrees of freedom over the walker's evolution. We refer to these types of systems as Chiral Quantum Walks (CQWs) \cite{lu_review_CQW}. New ways to drive the evolution imply new applications for CQWs, which include routing of quantum information \cite{sauglam_CQW_routing}-\cite{bottarelli_CQW_routing}, quantum transport \cite{acuaviva_CQW_Qtransfer}-\cite{khalique_CQW_Qtransfer}-\cite{zimboras_CQW_Qtransfer}, quantum algorithms \cite{wong_CQW_Algorithm}-\cite{Q-C_distance_2}, and applications in quantum technologies such as batteries \cite{cavazzoni_CQW_batteries}. 

However, to what extent can chirality-optimization of a search algorithm or a transport problem, via CQWs, be pushed? In this work, we attempt to answer this question for the case of CQWs on circulant graphs—that is, CQWs where the generator is a circulant matrix. We take into consideration as fundamental bound the Quantum Speed Limit (QSL) \cite{review_qsl_frey}-\cite{review_qsl_campbell} which, in its simplest form, set the minimum time required for a quantum state to evolve into an orthogonal one. We mostly focus on CQWs on circulant graphs, 
because their rotational symmetry makes them analytically tractable, while still producing rich, non-classical quantum behavior, and provide concrete structures for building efficient Hamiltonian simulation circuits 

After reviewing Quantum Speed Limit and the evolution of chiral Quantum Walks on circulant graphs in Sec. \ref{sec:theory}, in Sec.\ref{sec:general_qsl} we provide the full expression of the QSL for a generic 
state of a walker on a circulant graph, highlighting dependencies on the chiral phases. We also provide a method to map the dynamics of states in graphs with few sites to higher dimensional ones. This is useful since, generally, it is easy to provide fully analytical results only for small graphs. In Sec.\ref{sec:ring}, we focus on the simplest of circulant graphs: Ring graph. Even in this simplest case our general expression for the QSL turns out to be a function of two complex variables; therefore, rather than keeping it general, we select three paradigmatic types of input states: Localized states, the simplest state from the bound-saturating family and a superposition of opposite momentum, that can be considered as a probe of chirality for the system. We see how chirality affects their bound and how close they are to saturating it.
Finally in Sec.\ref{sec:next_nearest} we repeat the same analysis adding a second nearest coupling to the nodes of the Ring graphs. Here we define a "Fidelity" to saturation function.

\section{Theoretical Framework}
\label{sec:theory}

\subsection{Chiral Quantum Walks on Circulant Graphs}
\label{subsec:cqw}
In a CTQW the walker's dynamics is confined on a set of sites or nodes organized through some connections. In particular, given $V$ a set of sites $V=\{v_1, ....,v_N\}$ on a plane, if two elements $v_j,v_k \in V$ are connected we call this connection an Edge and write it as $(v_j,v_k) \in E$ with $E$ the associated set of Edges. Then we define a \textit{Graph} $G$ the collection of these two sets $G(V,E)$.  
The Topology of a graph can be represented with his connection matrix or \textit{Adjacency} matrix, defined as
\begin{equation}
A_{j,k} = 
\begin{cases} 
1 & \text{if } (v_j,v_k)\in E(G) \\
0  & \text{otherwise, } 
\end{cases}
\end{equation}
or alternatively with the Laplacian matrix $L(G)=D(G)-A(G)$, with $D(G)$ the diagonal matrix of degrees, $D_{j,k}=d_j \delta_{j,k}$. A circulant graph is such that every row of his Laplacian/Adjacency matrix is a right cyclic shift of a  sliding vector $\bar{c}=\{c_1,c_2,....,c_N\}$. They have eigenvalues $\psi_m = \sum_{k=1}^N c_k e^{-i\frac{2\pi m}{N}(k-1)}$ with $N$ the number of sites, while every circulant matrix share the same eigenvectors $ \Psi^{(m)}_k= 1/\sqrt{N} e^{-i\frac{2\pi m}{N}k}.$ A CTQW on a graph than, is a quantum system where the Hilbert space is spanned by the site vectors $\{|j\rangle\}$ that identify the walker on the site $j$ and the unitary evolution given by the Laplacian/Adjacency as dynamics generator $H=JL,JA$, with $J$ some transition rate between sites. $L$ and $A$ can lead to very different dynamics \cite{Laplacian_vs_adjacency}, for circulant graphs, which are regular, they differ only by a global phase factor. The probability of finding a walker on the site $|k\rangle$ at time $t$ starting from site $|j\rangle$ is $|\langle k|\exp{[-iJLt]}|j\rangle|^2$. Adjacency and Laplacian are real symmetric matrices for simple graph, but we can add some complex phases to the off-diagonal terms, while respecting hermitian condition, and maintaining unitary evolution. This result in a CQW and the complex terms are called chiral phases. Generally, it is not easy to introduce chirality into the system, as there may exist \textit{quasi-gauge} transformations \cite{Tesi_Frigerio} that eliminate the phases. However, a sufficient condition for achieving pure chirality is to ensure that the net flux of phases around a loop of the graph is non-zero.

We will consider circulant graphs with $N$ sites, $s$ chiral parameters $\{\phi_1,\dots,\phi_s\}$ and sliding vector $\bar{c} = \{d,e^{i\phi_1}, \dotsb, e^{i\phi_{s}}, 0,\dotsb,0, e^{-i\phi_{s}}, \dotsb,  e^{-i\phi_1} \}$. The Hamiltonian can be written in Dirac notation as
\begin{equation}
    H = d \sum_{j=1}^N \ket{j}\bra{j} - J \sum_{l=1}^s \sum_{j=1}^N \left( e^{i\phi_l} \ket{j+l}\bra{j} + h.c. \right),
    \label{eq:H_general}
\end{equation}
with periodic boundary condition $\ket{N+1}=\ket{1}$ and $d$ the on-site energy term. The eigenvalues of $H$ are given by
\begin{equation}
    E_m = d - 2J \sum_{l=1}^s \cos\left(\frac{2\pi m l}{N} + \phi_l\right),
    \label{eq:eigenvalues}
\end{equation}
while the eigenvectors are the standard circulant eigenvectors $\ket{\Psi^{(m)}} = \frac{1}{\sqrt{N}}\sum_{j=1}^N e^{-i\frac{2\pi m j}{N}}\ket{j}$.
\begin{figure}
    \centering
    \includegraphics[width=1\linewidth]{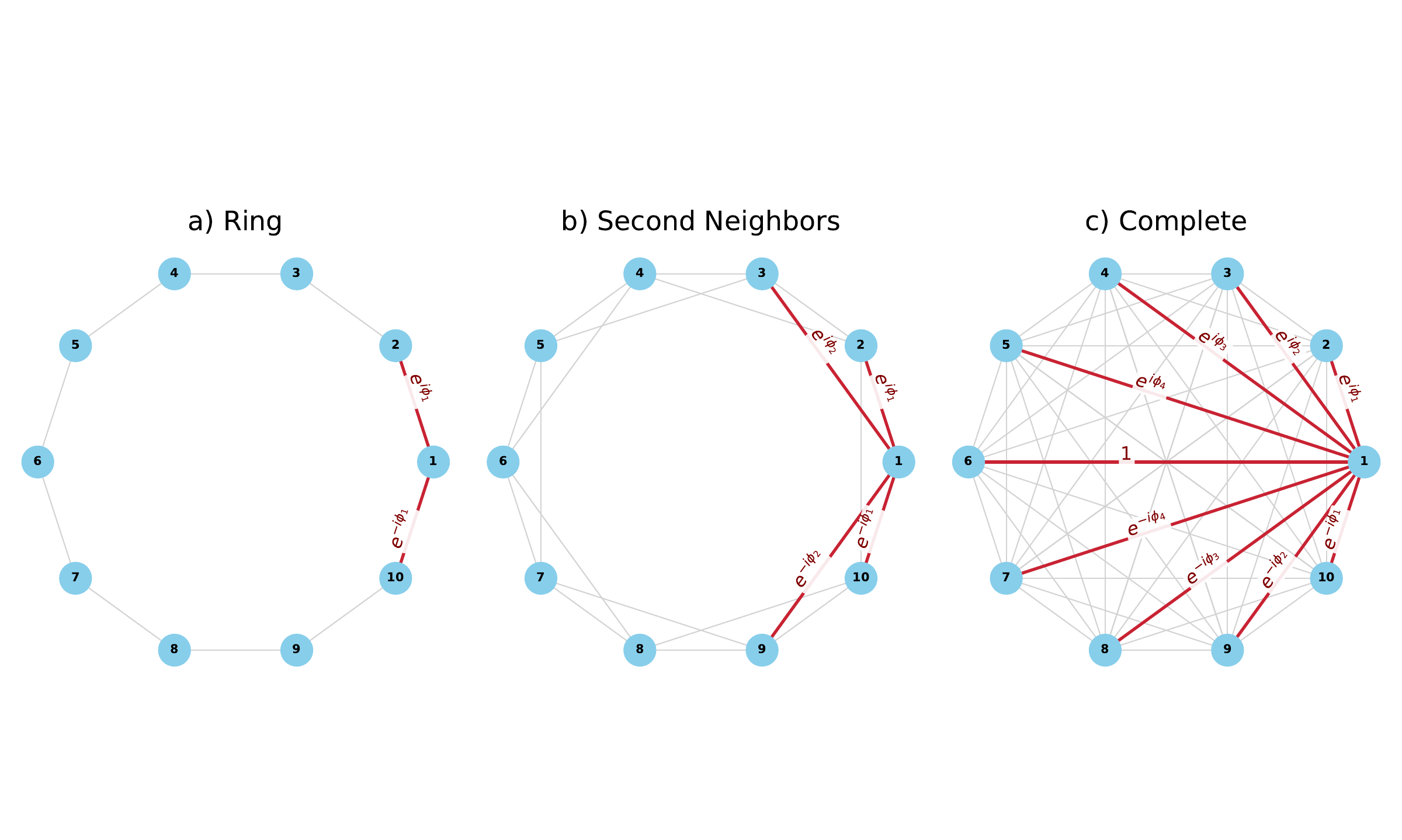}
    \caption{Three $N=10$ circulant graphs with chiral phases and their connections. Edges of the first node are highlighted in red for each graph.  a) A ring graph where we can only set a s=1 number of chiral phases, called $\phi_1$. b) Ring graph with second neighbors connections, with two chiral parameters $\phi_1,\phi_2$. c) A complete graph with the maximum chiral parameters allowed $s=\lfloor \frac{N-1}{2}\rfloor=4$, indexted as $\phi_1,\phi_2,\phi_3,\phi_4$. The $N/2$ distance connection is self-conjugated and therefore must be real.}
    \label{fig:circulant_graphs}
\end{figure}

\subsection{Quantum Speed Limit}
\label{subsec:qsl}
We know that, given an axiomatic formulation of quantum mechanics and imposing canonical commutation relation $[\hat{p},\hat{q}]=-i\hbar$, the Heisenberg uncertainty principle can be derived from the Cauchy–Schwarz inequality. The general relation, which holds for every pairs of incompatible observables, is interpreted as the impossibility of simultaneously measure the two observables, or at least of simultaneously estimate, with arbitrary precision, parameters associated with these observables \cite{kholevo_gen_cramer-rao}-\cite{frowis_cramer-rao_uncertainty}. An interpretation that becomes less obvious when the indeterminacy concerns time and energy, as we do not know how to associate a self-adjoint operator with the parameter $t$. The first proposal, due to Mandelstam and Tamm \cite{mandelstam_tamm_qsl}, was to interpret it as a relation concerning the intrinsic timescale of Schrödinger evolution. They derived an inequality based on the energy dispersion of an input state $|\xi\rangle$, which we call the MT bound $t \geq \frac{\pi\hbar }{2\Delta H_{\xi}} \equiv \tau_{QSL}^{MT}$, where $\Delta H_{\xi}=\sqrt{\langle H^2 \rangle_{\xi}-\langle H \rangle_{\xi}^2}$. Later also Margolus and Levitin derived an alternative bound based on the expectation energy of the input state $t\geq \frac{\pi \hbar}{2|\langle H \rangle_{\xi}-E_{GS}|}\equiv \tau_{QSL}^{ML}.$ 
Generally, a unified Quantum Speed Limit is set as
\begin{equation}
        \tau_{QSL}=\max \left\{\frac{\pi\hbar }{2\Delta H_{\xi}},\frac{\pi \hbar}{2|\langle H \rangle_{\xi}-E_{GS}|}\right\},
        \label{eq:qsl_general}
\end{equation}
which means that given an input state $|\xi\rangle$ in a Hilbert space, it cannot evolve into an orthogonal one in less than $\tau_{QSL}$. From now on we set $\hbar=1$. Levitin and Toffoli demonstrated \cite{levitin_toffoli_fundamental_qsl} that the two bounds are \textit{tight}—that is, if $\Delta E \neq |\langle E \rangle-E_{GS}|$, $\tau^{MT}_{QSL}$ and $\tau^{ML}_{QSL}$ cannot be \textit{simultaneously} saturated; however, one can always find a non-saturating sequence of states that approaches the unified bound arbitrarily closely. They also proved that the only set of states for which the MT and ML bounds are both saturated is a superposition of an exited energy level with the ground-state  $|\psi\rangle=1/\sqrt{2} (|E_{GS}\rangle + |E_n\rangle)$. Note as saturating your own speed limit does not mean being the fastest possible state. Below we study the ground and first distinct excited superposition as
a representative element of the saturating family. We will refer to it as Simplest Saturating state: $|\psi_{s}\rangle = 1/\sqrt{2}(|E_{GS}\rangle+|E_I\rangle)$.

To conclude, notice that if we are interested in the saturation of the unified QSL (\ref{eq:qsl_general}), rather than the simultaneously one of the MT ML bounds, the family of saturating states enlarge to $|\Psi_s\rangle=1/\sqrt{2}(|E_m\rangle+e^{i\eta}|E_n\rangle)$ with $m\not =n$.

\section{QSL on Chiral Circulant Graphs}
\label{sec:general_qsl}
First of all, we wish to answer the question of what the QSL is for the most generic state in an equally generic circulant graph of the form (\ref{eq:H_general}) with $s$ chiral parameters. Since we know the system's spectrum we are able to provide an analytical expression of it.
Taking a normalized generic superposition of localized states $\ket{\xi} = \sum_{j=1}^N c_j \ket{j}$, we can express the mean energy and variance of (\ref{eq:qsl_general}) in terms of coherences between sites. Specifically, defining some complex variables as the mean values of the translational operator and its powers
\begin{align}
    S_l &\equiv \sum_{j=1}^N c_{j+l}^* c_j=\langle \mathbb{T}^l\rangle_{\xi}, \label{eq:Sl} \\
    T_{l,t}^\pm &\equiv \sum_{j=1}^N c_{j+t \pm l}^* c_j=\langle \mathbb{T}^{t\pm l}\rangle_{\xi}, \label{eq:Tlt}
\end{align}
for $l,t=1,\dots,s,$ we find
\begin{equation}
    \expect{H}_\xi = d - 2J \Re\left[ \sum_{l=1}^s e^{i\phi_l} S_l \right],
    \label{eq:mean_H}
\end{equation}
and
\begin{equation}
    \Delta H_\xi = \sqrt{2}|J| \sqrt{ \Re\left[ \sum_{l,t=1}^s e^{i(\phi_t+\phi_l)} T_{l,t}^+ + e^{i(\phi_t-\phi_l)} T_{l,t}^- \right] - 2\Re\left[ \sum_{l=1}^s e^{i\phi_l} S_l \right]^2 },
    \label{eq:var_H}
\end{equation}
Where $\mathbb{T}$ is such that $\mathbb{T}|j\rangle=|j+1\rangle$.
This general result shows that chirality enters the QSL through the phase factors $e^{i\phi_l}$ weighted by the state's coherences $S_l$ and $T_{l,t}^\pm$. Consequently, if the initial state has no overlap with the same translated by $l$ or $t\pm l$, its QSL dependence on chirality is minimal and due solely to the ground-state energy. Since $\mathbb{T}$ is unitary, $|S_l|, |T^{\pm}_{t,l}| \leq 1$. 

Studying the functions (\ref{eq:mean_H})–(\ref{eq:var_H}) of complex variables would make it possible to identify states with minimal QSL, given a graph with its parameters. Since the complexity of the two functions, we will focus instead on the opposite problem: selecting states relevant to the topology of the problem and optimizing their QSL with respect to chiral phases.

\subsection{Circulant Reduction}
\label{subsec:reduction}
Analytically evaluating states evolution in circulant graphs is always possible on those with few nodes, unlike working with generic $N$. In this regard we prove a useful property: the dynamics of a state in an $N$-site circulant graph can be exactly mimicked by a symmetric state in an $mN$-site graph, with $m\in \mathbb{N}$. This ``circulant reduction'' allows one to extrapolate analytical results from small graphs to larger ones. Under suitable conditions, we can also transfer the simplest saturating state form.

The underlying reason is related to the sectors of the irreducible representations of $C_{mN}$, compatible with the symmetry $j\sim j+N$, which correspond to the irreducible of $C_N$. However, we can easily see this by noting that given a circulant graphs with $mN$ nodes and s chiral parameters $H_{C_{mN}}$, the symmetric states 
\begin{equation}
    |S_j\rangle = \frac{1}{\sqrt{m}}\sum_{p=0}^{m-1}|j+pN\rangle,
    \label{eq:simm_S_states}
\end{equation}
for $j=1,\dots,N$, evolve in $H_{C_{mN}}$ as a single localized state $|j\rangle$ in a graph with $N$ nodes $H_{C_{N}}$. In particular, the following property holds
\begin{equation}
    \langle k |H^p_{C_N}|j\rangle = \langle S_k |H^p_{C_{mN}}|S_j\rangle \quad \forall p\in\mathbb{N}.
    \label{eq:reduction_prop}
\end{equation}
As localized states, (\ref{eq:simm_S_states}) are an orthonormal set of vectors $\langle S_k|S_j\rangle=\delta_{k,j}$.

We can also adapt this property to the simplest saturating state: given a CQW on a graph with Hamiltonian $H_{C_N}$ and one with $H_{C_{mN}}$, given the saturating state with decomposition $|\psi_{s}\rangle = \sum_{j=1}^N c_j|j\rangle$ in the first graph:
\begin{proposition}
    Under the assumption that there exists a set of chiral parameters $\{\phi_1,\dotsb,\phi_s\}$ such that the ground-states of the two graphs coincide $E_{GS}^{C_{mN}}=E_{GS}^{C_{N}}$, a saturating state in the larger graph is given by
    \begin{equation}
        |\tilde{\psi}\rangle = \sum_{j=1}^Nc_j |S_j\rangle
    \end{equation}
    and has the same bound of $|\psi_{s}\rangle$.
    \label{prop:reduction_property}
\end{proposition}
From (\ref{eq:reduction_prop}) it is clear that $|\psi_{s}\rangle$ and $|\tilde{\psi}\rangle$ have the same dynamics. It is also clear that $\langle H_{C_N}\rangle, \Delta {H_{C_N}}$ must be equal respectively to $\langle H_{C_{mN}}\rangle, \Delta {H_{C_{mN}}}$. $|\psi_{s}\rangle$ is a saturating state, then its ML and MT bound coincide, which means $\Delta {H_{C_N}}=|\langle H_{C_N}\rangle-E_{GS}^{C_{N}}|$. If the two ground states coincide, this last equation is true also for the larger network $\Delta {H_{C_{mN}}}=|\langle H_{C_{mN}}\rangle-E_{GS}^{C_{mN}}|$ and since $|\tilde{\psi}\rangle$ has a unique bound, it must be a saturating state. 

There are two remarks to be made about: First, we do not know what state of the saturating family, for $C_{mN}$, $|\tilde{\psi}\rangle$ has become; second, if we are interested in the unified QSL and we start with a saturating state of the form $1/\sqrt{2}(|E_m\rangle+e^{i\eta}|E_n\rangle)$, we do not need the requirement on the equality of the ground-states.

Property \ref{prop:reduction_property} is particularly interesting because, even if the spectrum of circulant matrices is known (\ref{eq:eigenvalues}), we often do not know how to order these eigenvalues for arbitrary $N$—something that is always feasible for graphs with few nodes.

\section{QSL on Chiral Rings}
\label{sec:ring}

We now specialize to the ring graph $C_N(\phi)$, the simplest type in the circulating family. Since every nodes has two nearest neighbor we can only set a single chiral phase $\phi$. The Hamiltonian is
\begin{equation}
    H = d \sum_{j} \ket{j}\bra{j} - J \sum_{j=1}^N \left( e^{i\phi} \ket{j+1}\bra{j} + h.c. \right),
    \label{eq:H_ring}
\end{equation}
basically a tight-binding model with a periodic boundary condition $|N+1\rangle=|1\rangle$. The spectrum is given by the eigenvalues (\ref{eq:eigenvalues}) with $s=1$. Note that the effect of chirality is to shift the argument of cosine, thereby altering ordering and degeneracy of the spectrum. Indeed, for generic values of $N$, it is not possible to provide an analytical expression for the ground-state in terms of the chiral phase.

The QSL of a generic sate, in terms of our general result (\ref{eq:mean_H})–(\ref{eq:var_H}), is really simplified as we have single complex variables $S$ and $T\equiv T^+$, while $T^-=1$. All in all the minimal time to evolve a generic superposition of localized state with coefficients $c_j$ into an orthogonal one is 
\begin{equation}
    \tau_{QSL}=\max \left\{\frac{\pi}{2\sqrt{2} |J| \sqrt{1+\Re{\left[e^{i2\phi}T\right]-2\Re{\left[e^{i\phi}S\right]^2}}}}, \frac{\pi}{2|d-2J\Re{\left[e^{i\phi}S\right]}- E_{GS}|} \right\}.
    \label{eq:qsl_general_ring}
\end{equation}
Now, we choose some states that we consider interesting in the context of the ring topology, and see what form the expression (\ref{eq:qsl_general_ring}) takes. As they are the protagonists of most CTQWs applications, we choose localized states as a first type. Then we should consider $|\psi_s \rangle$ as the simplest example of those states that saturate their own QSL. We are particularly interested in its decomposition on localized states, again for practical applications. Finally we choose a state superposition of opposite momentum that behaves as a probe of chirality for the system.

Before that, in appendix \ref{app:chiral_current} we recall a form of a chiral current on the ring to clarify the role of chirality. It is interesting to note that with this operator we can set an upper bound to the value of the MT QSL. In particular, taking the general uncertainty relation for $H$ and a density matrix $\rho_j=|j\rangle\langle j|$ in the usual generic state $|\xi\rangle$ 
\begin{equation}
    \Delta H\Delta\rho_{j}\geq \frac{1}{2}|\langle[H,\rho_j]\rangle_{\xi}|,
\end{equation}
we can set $\langle[H,\rho_j]\rangle_{\xi} = \langle \hat{J}_{j\rightarrow j+1} \rangle_{\xi}-\langle \hat{J}_{j-1\rightarrow j} \rangle_{\xi}$ while $1/2 \geq \Delta\rho_{j}$ such that
\begin{equation}
    \tau_{QSL}^{MT} \leq \frac{\pi}{2|\langle \hat{J}_{j\rightarrow j+1} \rangle_{\xi}-\langle \hat{J}_{j-1\rightarrow j} \rangle_{\xi}|}.
    \label{eq:MTbound_chiralCurrent}
\end{equation}
Here we are not saying that the state $|\xi\rangle$ will evolve into an orthogonal one in less than this value, we are saying that the MT limit itself is bounded by this amount. In the denominator we can recognize a discrete version of the current divergence on the ring.

\subsection{Localized States}
\label{subsec:localized}
\begin{figure}
    \centering
    \includegraphics[width=0.9\linewidth]{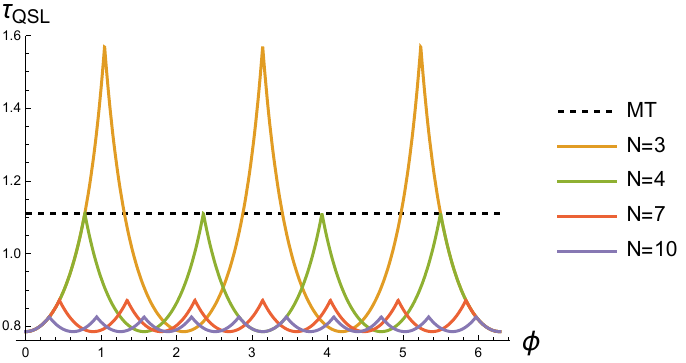}
    \caption{Mandelstam-Tamm bound (dashed black line) and Margolus-Levitin bound (solid colored lines), for a single localized state in rings with $N=3,4,7,10$ sites, as functions of the chiral parameter. Both are evaluated with the transition rate $J=1$.}
    \label{fig:MT_vs_ML_bound_ring}
\end{figure}

A single localized state $\ket{j}$ has no coherences terms with any other nodes in the graph or equivalently $S=T=0$. The QSL dependency on chirality is due to the ground-state energy which we write implicitly indexing the smallest eigenvalue as $\mu$:
\begin{equation}
    \QSL = \max\left\{ \frac{\pi}{2\sqrt{2}|J|}, \frac{\pi}{4|J\cos(\frac{2\pi\mu}{N}+\phi)|} \right\}.
    \label{eq:qsl_localized}
\end{equation}
For rings that are not triangles, $N>3$, the MT bound dominates (FIG.\ref{fig:MT_vs_ML_bound_ring}), and the QSL is independent of chirality and number of sites.
If $N\not =4$, localized states do not coincide with the saturating states i.e they do not saturate the found limit. In principle we can try to optimize the parameter $\phi$ such that the return amplitude $\langle j|j(t)\rangle$ vanishes in the shortest possible time. but again, for $N\geq5$ this time can be considered chiral-independent: (using the rescaled time $Jt\rightarrow t$)
\begin{equation}
    |\langle j|j(t)\rangle| = |\sum_{m=1}^N e^{-iE_mt}|\langle j |\Psi^{(m)}\rangle|^2| = |\sum_{p=-\infty}^{\infty} J_{pN}(2t) e^{ipN\left(\frac{\pi}{2} + \phi\right)}|,
\end{equation}
with $J_k(x)$ the k-th Bessel function of the first kind. Since these are damped function for $|x|<k$, only the $p=0$ term will contribute for increasing N in the last summation. 
Equivalently while $t<N/2$ we can set  
\begin{equation}
    |\langle j|j(t)\rangle| \approx|J_0(2t)|.
    \label{eq:small_time_inv_ring}
\end{equation}
This is reasonable, until the walker's wave function reaches the site opposite to its starting point, it does not see the periodic boundary condition. The ring is therefore effectively a linear chain in this regime that has no loops and therefore no chiral dependence.
\begin{figure}
    \centering
    \includegraphics[width=1\linewidth]{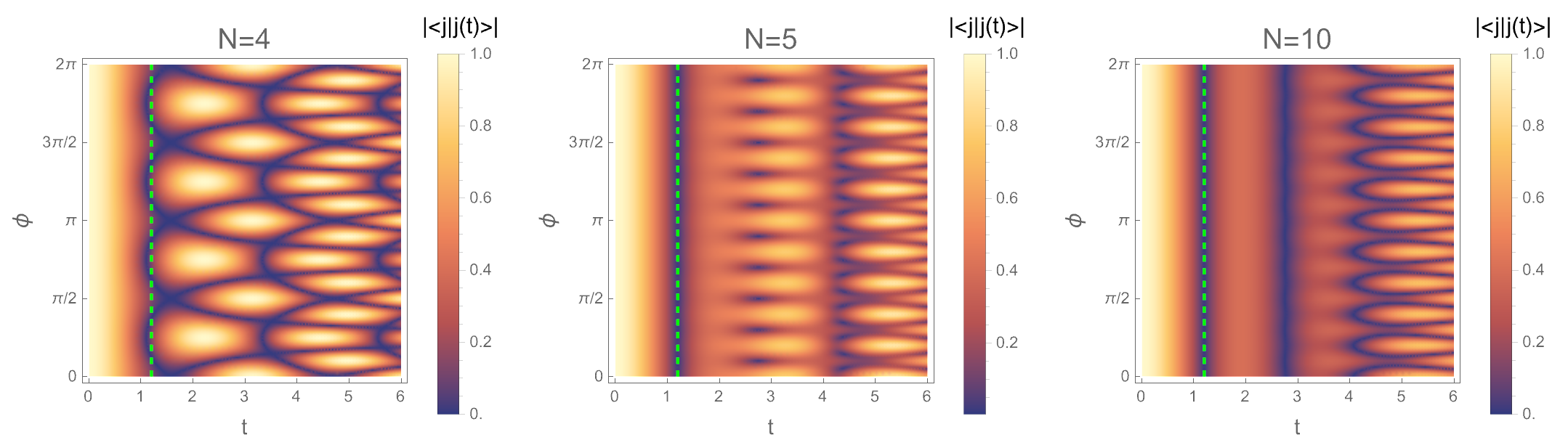}
    \caption{Return amplitude $|\langle j|j(t)\rangle|$ of the localized state as a function of time $t$ and the chiral parameter $\phi$, for rings with $N=4,5,10$ sites. The dashed green line is the first zero of the bessel function $J_0(2t)$.}
    \label{fig:Return_amp_ring}
\end{figure}

\subsection{The Simplest Saturating State}
\label{subsec:optimal}
The simplest saturating state is a superposition of the ground-state and the first excited state. We can provide an analytical ordering of these two levels in rings by fixing the chiral phase as $\phi = k\pi/N$ with $k \in \mathbb{N}$, but this split the problem into two cases. If $k$ is even, we have $E_{GS} = E_{m=N-\frac{k}{2}}$ and $E_I = E_{m=N-\frac{k}{2}\pm 1}$ degenerate, so the relative bound is
\begin{equation}
    \QSL = \frac{\pi}{2 - 2\cos(2\pi/N)}
    \label{eq:qsl_opt_even}
\end{equation}
and the corresponding state 
\begin{equation}
    |\psi_{s}\rangle = \frac{1}{\sqrt{2}}(|\Psi^{(N-\frac{k}{2})}\rangle + \alpha |\Psi^{(N-\frac{k}{2}+1)}\rangle + \beta |\Psi^{(N-\frac{k}{2}-1)}\rangle),
\end{equation}
$|\alpha|^2+|\beta|^2=1$. Setting $\alpha=\beta=1/\sqrt{2}$, the last is rewritten in terms of localized ones as
\begin{equation}
    |\psi_{s}\rangle = \frac{1}{\sqrt{2N}}\sum_{j=1}^N e^{i\pi kj/N} \left(1+\sqrt{2}\cos\frac{2\pi j}{N}\right)|j\rangle.
    \label{eq:opt_state_even}
\end{equation}
If $k$ is odd, the ground-state also becomes degenerate $E_{GS}=E_{m=N-\frac{k-1}{2}} = E_{m=N-\frac{k-1}{2}-1}$ and $E_I=E_{m=N-\frac{k-1}{2}+1}=E_{m=N-\frac{k-1}{2}-2}$. the QSL than is
\begin{equation}
    \QSL = \frac{\pi}{4\sin(\pi/N)\sin(2\pi/N)}.
    \label{eq:qsl_opt_odd}
\end{equation}
and 
\begin{equation}
    |\psi_{s}\rangle = \frac{1}{\sqrt{2}}(\alpha|\Psi^{(N-\frac{k-1}{2})}\rangle + \beta |\Psi^{(N-\frac{k-1}{2}-1)}\rangle + \gamma |\Psi^{(N-\frac{k-1}{2}+1)}\rangle + \delta|\Psi^{(N-\frac{k-1}{2}-2)}\rangle), 
\end{equation}
$|\alpha|^2+|\beta|^2 = |\gamma|^2+|\delta|^2=1 $.
Again, by equating these coefficients one gets
\begin{equation}
    |\psi_{s}\rangle = \frac{2}{\sqrt{N}}\sum_{j=1}^N e^{i\pi kj/N}\cos\frac{2\pi j}{N}\cos\frac{\pi j}{N}|j\rangle.
    \label{eq:opt_state_odd}
\end{equation}
Note that in a $N=4$ ring with $\phi = \pi/4$ ($k=1$), the saturating state (\ref{eq:opt_state_odd}) results in a single localized state. This is in agreement with FIG.\ref{fig:MT_vs_ML_bound_ring}, where for the square, MT and ML bound of the localized state coincide in $\phi=\pi/4$, indicating it is a saturating one.
The explicit form of the state and its QSL can be summarized as 
\[
\begin{array}{c|c|c|c}
 |\psi_{s}\rangle & c_j(k) & S(k) & T(k) \\ \hline
k \ \text{Even} & \frac{1}{\sqrt{2N}}e^{i\pi k j /N}(1+\sqrt{2}\cos 2\pi j/N) & \frac{1}{2}e^{-i\pi k /N}(1+\cos2\pi /N) & \frac{1}{2}e^{-i2\pi k /N}(1+\cos4\pi /N)\\[8pt]
k \ \text{Odd} & \frac{2}{\sqrt{N}}e^{i\pi kj/N}\cos\frac{2\pi j}{N}\cos\frac{\pi j}{N} & e^{-i\pi k/N}\cos\frac{2\pi}{N}\cos\frac{\pi }{N} &  e^{-i\pi 2k/N}\cos\frac{4\pi}{N}\cos\frac{2\pi }{N}.\\[8pt]
\end{array}
\]

\begin{figure}[htbp]
    \centering
    \begin{subfigure}[b]{0.48\textwidth}
        \centering
        \includegraphics[width=\textwidth]{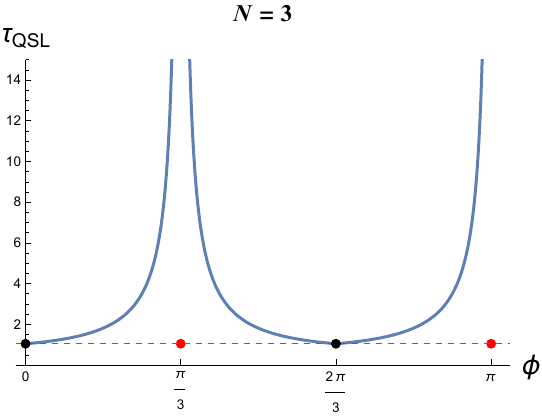}
        \caption{}
    \end{subfigure}
    \hfill
    \begin{subfigure}[b]{0.48\textwidth}
        \centering
        \includegraphics[width=\textwidth]{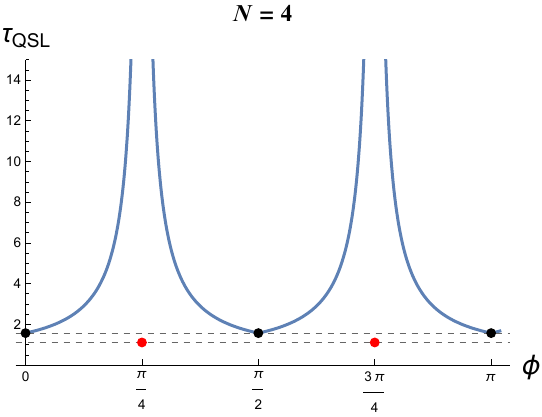}
        \caption{}
    \end{subfigure}
    
    \vspace{0.5cm} 
    
    \begin{subfigure}[b]{0.48\textwidth}
        \centering
        \includegraphics[width=\textwidth]{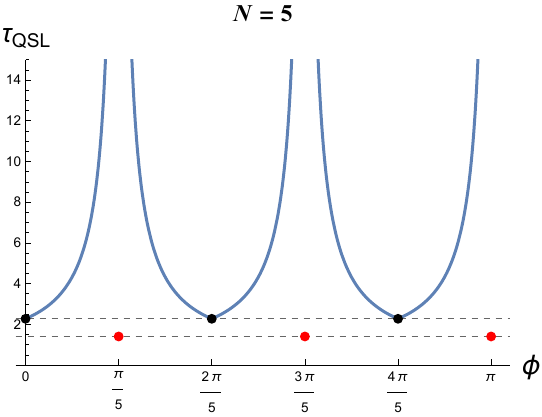}
        \caption{}
    \end{subfigure}
    \hfill
    \begin{subfigure}[b]{0.48\textwidth}
        \centering
        \includegraphics[width=\textwidth]{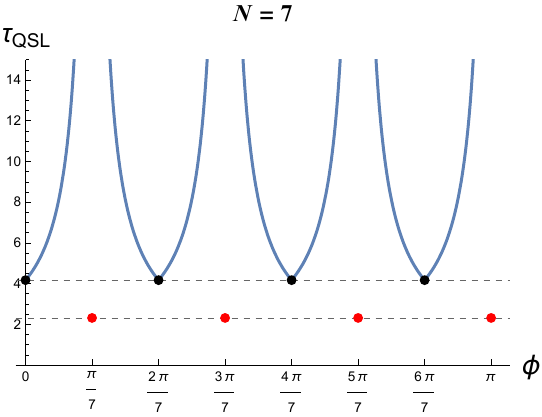}
        \caption{}
    \end{subfigure}
    
    \caption{QSL of the simplest saturating state as a function of the chiral parameter $\phi$ in ring graphs with a) N=3, b) N=4, c) N=5, d) N=7 sites. Black points are local and stable minima of QSL while red point are global and non-physical ones, as an infinitesimal variation in $\phi$ from this points makes the QSL blow up. Fore case a), the minima are all global.}
    \label{fig:stable_unstable_opt_qsl}
\end{figure}

\begin{figure}
    \centering
    \includegraphics[width=0.9\linewidth]{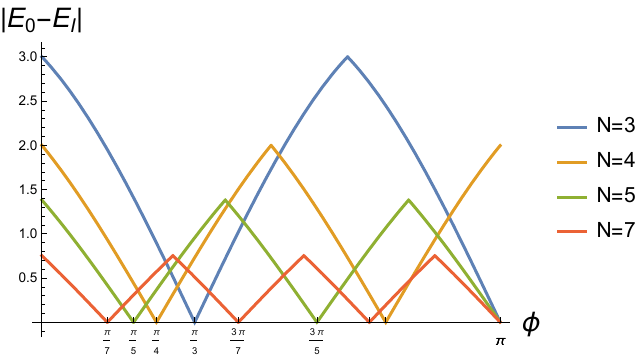}
    \caption{Absolute value of the difference between the first two eigenvalues of chiral rings with $N=3,4,5,7$ sites. In odds multiples of $\pi/N$ the two levels coincide and the first exited state becomes the third eigenvalue $E_{II}$.}
    \label{fig:E0_vs_E1_ring}
\end{figure}

For generic values of $\phi$ and $N$ QSL can be evaluated numerically as in FIG.\ref{fig:stable_unstable_opt_qsl}, where it is easy to see that the previous points $\phi = k \frac{\pi}{N}$, for $k\in \mathbb{Z}$, are minima of the function. In particular, points with $k$ even are local minima, while those with $k$ odd are global minima. An important observation here is that global minima are also "unstable" or non-physical points, as an infinitesimal variation $\epsilon$ from them blows up the QSL, while the local one are stable.
This behavior is due to our definition of first excited state. In FIG\ref{fig:E0_vs_E1_ring} is reported the difference of the first two levels $|E_0-E_I|$ of the rings as a function of chirality. In odds multiples of $\pi/N$ this difference cancels out such that the degeneration of G.S. increases and the new first excited state is $E_{II}$. Actually, this is a discontinuity of the third kind which at the denominator of QSL results in FIG.\ref{fig:stable_unstable_opt_qsl}.

If one want to provide fully analytical results, the alternative to this type of approach on the saturating states is ordering the energy levels for simple graphs with $N=4, 5$ and using the reduction property (\ref{eq:reduction_prop}) to export them in graphs with $N=8, 10, 12, 15, \dots$

\subsection{Superposition of Opposite Momentum}
\label{subsec:opposite}
Consider the state $\ket{\psi_m^+} = \frac{1}{\sqrt{2}}(\ket{\Psi^{(m)}} + \ket{\Psi^{(N-m)}})$. In non-chiral rings, this state does not evolve since $E_m=E_{N-m}$. Indeed, this is no longer true with chirality, where the two vectors begin to accumulate a relative phase. Formally, the Krylov subspace \cite{novo_systematic_dynam_reduction} of $|\psi^+_m\rangle$ for the ring $\mathcal{K}(H, |\psi^+_m\rangle)$ expands from one to two dimensions. We can set as basis of this two-dimensional space $\{|\psi_m^+\rangle, |\psi_m^-\rangle\}$ with $\ket{\psi_m^-} = \frac{1}{\sqrt{2}}(\ket{\Psi^{(m)}} - \ket{\Psi^{(N-m)}})$.
The evolution of $|\psi^+_m\rangle$ is than a Qubit evolution
\begin{equation}
    |\psi^+_m(t)\rangle = e^{-i\Sigma_mt}\left[\cos(\delta E_m t)|\psi_m^+\rangle-i\sin(\delta E_mt)|\psi_m^-\rangle \right],
\end{equation}
with $\Sigma_m = (E_m+E_{N-m})/2$, $\delta_m = (E_m-E_{N-m})/2$.
Since $\delta E_m(\phi)$ is a function of $\phi$, chirality not only allows the state to evolve, but directly influences its evolution velocity. Thanks to the sensitivity to the chiral parameter, this state can be considered as a probe for testing the chirality of the ring. 

\begin{figure}
    \centering
    \includegraphics[width=0.9\linewidth]{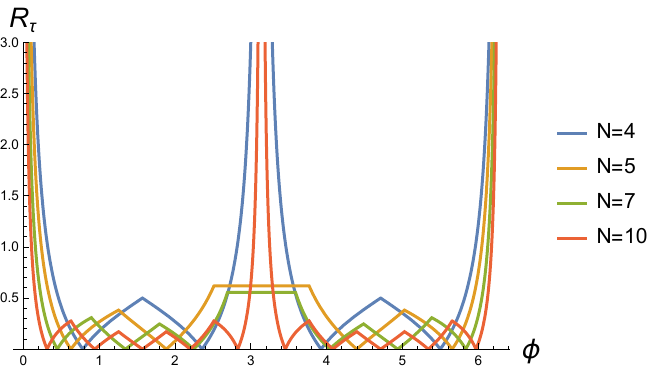}
    \caption{Ratio between the probe's QSL (\ref{eq:qsl_chirality_probe_ring}) and the simplest saturating state's QSL FIG. \ref{fig:stable_unstable_opt_qsl} as a function of the chiral parameter in rings with $N=4,5,7,10$ sites. All functions evaluated for $m=1$ and $J=1$. Generally the probe reaches its orthogonal state in less than the saturating one.}
    \label{fig:probe_QSL_ratio}
\end{figure}

$|\psi^+_m\rangle$ is a saturating state, where here the QSL is evaluated relatively to the two-dimensional dynamics of $H$ that $|\psi^+_m\rangle$ can explore. Specifically, it is 
\begin{equation}
    \tau_{QSL}=\frac{\pi}{2|\delta E_m|} = \frac{\pi}{4|J\sin \phi \sin \frac{2\pi m}{N}|},
    \label{eq:qsl_chirality_probe_ring}
\end{equation}
which is minimized if the chiral parameter is a odd multiple of $\pi/2$ regardless the value of $m$ and $N$. As we approach the non-chiral case $\phi \rightarrow 0$, $|\psi^+_m\rangle$ evolves more and more slowly and the QSL blow up. This is true also for $\phi = \pi$ where the energy levels return the same.
In FIG. \ref{fig:probe_QSL_ratio} the ratio $R_\tau$ of the QSL (\ref{eq:qsl_chirality_probe_ring}) over the one of the simplest saturating FIG. \ref{fig:stable_unstable_opt_qsl} is shown for different $N$, with $J=1$ and $m=1$, but the trend is the same for every level $m$. Generally the probe reaches its orthogonal state in less than the simplest saturating one. For odd values of $N$ the ratio is finite in a neighborhood of $\pi$, but diverges in that point as the QSL of $|\psi_s\rangle$ is fixed at (\ref{eq:qsl_opt_odd}) while the probe's QSL diverges.
For concrete applicability, the chirality probe can be written in terms of localized ones with decomposition
\begin{equation}
    c_j(m)=\sqrt{\frac{2}{N}}\cos\frac{2 \pi m j }{N}
\end{equation}
such that the general complex variables $S$ and $T$ become real $S(m)=\cos2\pi m/N$, $T(m)=\cos4\pi m/N$.

\section{Beyond the Ring: Next-Nearest-Neighbor Couplings}
\label{sec:next_nearest}

We try to extend our analysis to graphs with second-nearest-neighbor couplings $C_N^2(\phi_1,\phi_2)$ with two chiral phases $\{\phi_1,\phi_2\}$, the Hamiltonian is
\begin{equation}
    H = d\sum_j \ket{j}\bra{j} - J\sum_j (e^{i\phi_1}\ket{j+1}\bra{j} + \text{h.c.}) - J\sum_j (e^{i\phi_2}\ket{j+2}\bra{j} + \text{h.c.})
    \label{eq:H_2nn}
\end{equation}
and the spectrum is (\ref{eq:eigenvalues}) with $s=2$. Note as how adding just another nearest connection to the simplest case, the number of complex variables in our general expression (\ref{eq:mean_H})-(\ref{eq:var_H}) increases significantly: $\{S_1,S_2,T^{\pm}_{1,1},T^{\pm}_{1,2},T^{\pm}_{2,1},T^{\pm}_{2,2}\}$. So we chose to analyze the QSL of the same three type of state of the previous section. 

Generalizing the probe of chirality is immediate as the mismatching of energy levels due to chirality holds for every circulant graph. The result is again the evolution of a Qubit in a two-dimensional sub-dynamics of the system. In a general circulant graph the probe's QSL reads
\begin{equation}
    \tau_{QSL}=\frac{\pi}{4|J\sum_{l=1}^s\sin \phi_l \sin\frac{2\pi m l}{N}|}
    \label{eq:qsl_chirality_probe_general}
\end{equation}
and basically share the same properties of (\ref{eq:qsl_chirality_probe_ring}) with multiple chiral phases. The simplest saturating state and localized states show different behaviors.

\subsection{Localized states}
\label{subsec:localized_states_C2}
\begin{figure}
    \centering
    \includegraphics[width=1\linewidth]{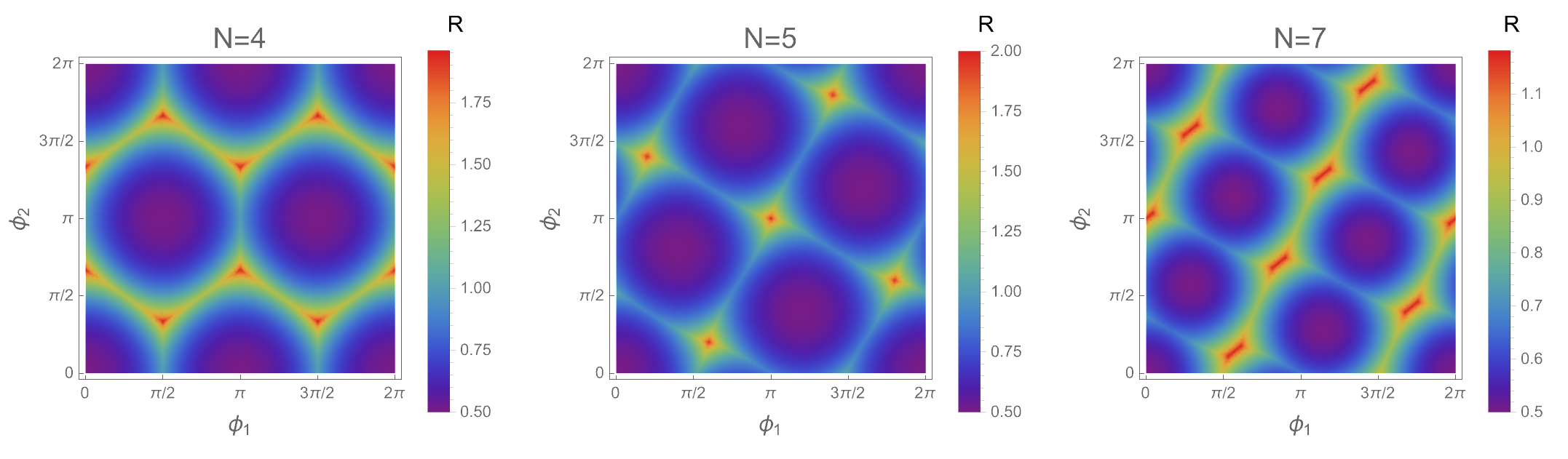}
    \caption{Ratio between the ML bound over the MT one, $R=\tau_{QSL}^{ML}/\tau_{QSL}^{MT}$ for a localized state as function of the two chiral phases in second-nearest-neighbor graphs  with $N=4,5,7$ sites. Unlike the ring, generally the MT QSL no longer dominates on the ML.}
    \label{fig:MT_vs_ML_second_coupl}
\end{figure}

As for the ring, with a single localized state $|j\rangle$ most of the complex variables vanish since there are no coherences terms in the initial state. This time the ground-state energy depends on two chiral phases and, in general, the MT bound no longer dominates on the ML. In FIG. \ref{fig:MT_vs_ML_second_coupl} the ratio $R=\tau_{QSL}^{ML}/\tau_{QSL}^{MT}$ is shown as a function of the two phases for different graphs.
The other difference is that now the evolution of these state strongly depends on chirality even for small $t$. Using the same expanction of the ring:
\begin{equation}
    |\langle j|j(t)\rangle| = |\sum_{p,k = -\infty}^\infty i^{kN-p}J_{kN-2p}(2Jt)J_{p}(2Jt)e^{i(kN\phi_1-2p\phi_1+p\phi_2)}|,
\end{equation}
indeed the argument (\ref{eq:small_time_inv_ring}) is not true anymore, this is meaningful as now the second-nearest couplings form triangle loops with the first ones. There is an optimization that we can perform over the chiral parameters to control the first zero of the return amplitude. In particular we can define a fidelity function as
\begin{equation}
    F_S(\ket{j}) = 1 - |\braket{j}{j(\QSL)}|^2,
    \label{eq:fidelity}
\end{equation}
that quantify how close the input state is to saturate it own bound. Note that the optimization of this function is not intended to make the first zero of $|\langle j|j(t)\rangle|$ as small as possible, but rather to make it more similar to its QSL. The (\ref{eq:fidelity}) is also valid for a general state $|\xi\rangle$ of the Hilbert space and clearly returns 1 for the saturating family $F(|\Psi_s\rangle)=1$.
\begin{figure}
    \centering
    \includegraphics[width=1\linewidth]{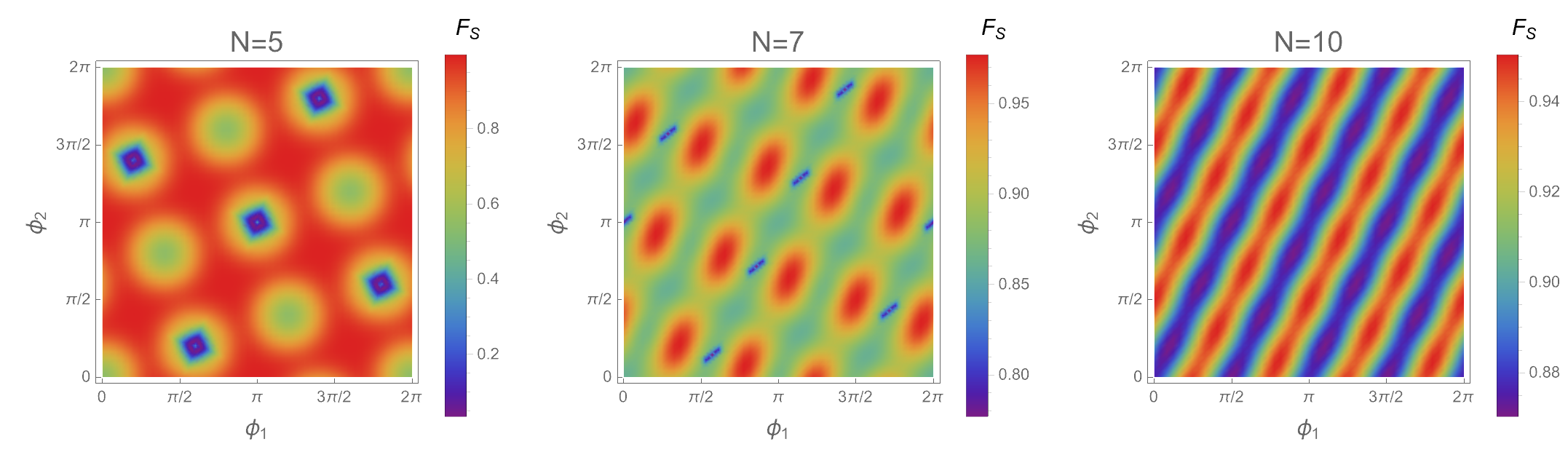}
    \caption{Saturating Fidelity (\ref{eq:fidelity}) for the localized state $|j\rangle$ as function of the chiral parameters in second-nearest-neighbor graphs with $N=5,7,10$ sites. The red regions are those for which $|j\rangle$ saturates—or nearly saturates—its QSL.}
    \label{fig:Optimality_Fidelity}
\end{figure}
In appendix \ref{app:Optimality Fidelity} we report the analytical derivation of $F_S$ for the case $N=4$. Although somewhat tedious, it is always possible to calculate this function for graphs with few nodes. If we are in a region of the chiral parameters where the MT bound dominates, we can directly extend $F_S$ to higher graphs with (\ref{eq:reduction_prop})-(\ref{eq:simm_S_states}); otherwise we have to chose a set of chiral phases such that the ground-states of the two graphs coincide.

\subsection{The Simplest Saturating State}
\label{subsec:otimal_state_C2}
Adding a cosine terms with a new chiral phase to the eigenvalues of the rings makes the level's ordering really challenging. It is possible to recover our analysis of section \ref{subsec:optimal} fixing the chiral phases $\phi_1=k\pi/N$, $\phi_1=p\pi/N$ and $k,p\in\mathbb{N}$, but we must add the constraint $p=2k$. With this, $E_{GS}$ is the same of the ring as $\cos x + \cos 2x$ has the same minima of $\cos x$. However, for the case of odd $k$ it is not obvious who is the first exited state. So we can set $E_{GS} = E_{m=N-\frac{k}{2}}$ and $E_I = E_{m=N-\frac{k}{2}\pm 1}$ only when $k$ is even. The corresponding bound is
\begin{equation}
    \tau_{QSL}=\frac{\pi}{4J(1-\cos3\pi/N \cos\pi/N)},
    \label{eq:qsl_optimal_C2}
\end{equation}
which are minima of the complete function $\tau_{QSL}(\phi,2\phi)$. The simplest saturating state form is exactly (\ref{eq:opt_state_even}), as all circulant matrices share the same eigenstates. Note as we are not able to identify unstable points in this case.

It is probably more interesting to try a gradual approach to chirality in next-nearest-neighbor graphs, starting with the study in the non-chiral case and than to a regime of weak chirality.

\subsubsection{Non-Chiral $C^2_N$ graphs}
We consider a non chiral system described by the Hamiltonian
\begin{equation}
    H = d\sum_j \ket{j}\bra{j} - J\sum_j (\ket{j+1}\bra{j} + \text{h.c.}) - \gamma\sum_j (
    \ket{j+2}\bra{j} + \text{h.c.}),
    \label{eq:H_2nn}
\end{equation}
where second-nearest-neighbors connections have a different transition rate $\gamma$. From a practical perspective, it would be realistic to consider $\gamma$ as a damping factor with respect to $J$, so that transitions to seconds neighbors are less likely. However, for now we leave it a generic positive value, to have the most general treatment.
The resulting spectrum is $E_m = d - 2J\cos(2\pi m/N) - 2\gamma\cos(4\pi m/N)$. 

\begin{figure}[htbp]
    \centering
    \begin{subfigure}[b]{0.48\textwidth}
        \centering
        \includegraphics[width=\linewidth]{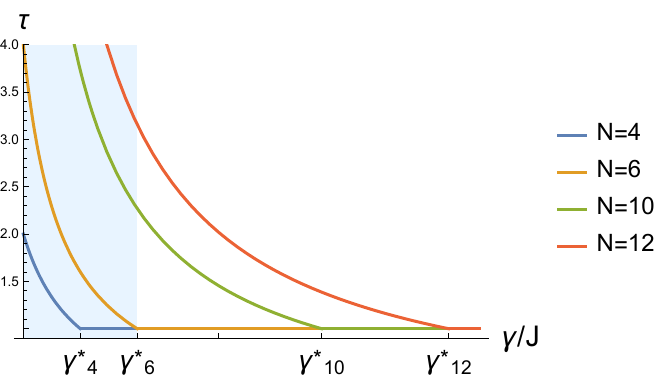}
        \caption{}
        \label{fig:non_chiral_qsl_C2_even}
    \end{subfigure}
    \hfill
    \begin{subfigure}[b]{0.48\textwidth}
        \centering
        \includegraphics[width=\linewidth]{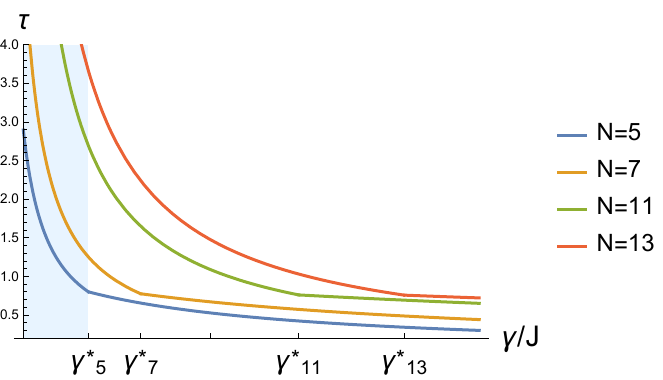}
        \caption{}
        \label{fig:non_chiral_qsl_C2_odd}
    \end{subfigure}
    \caption{Reduced QSL ($\tau = \tau_{QSL}*4J/\pi$) of the simplest saturating state as function of the ratio $\gamma/J$, for $C^2_N$ non-chiral graphs with a) even, b) odd number of sites. The light-blue region is the physically reasonable one, where $\gamma < J$.}
    \label{fig:non_chiral_qsl_C2}
\end{figure}

The exact QSL of $|\psi_s\rangle$ varies according to the parity of $N$. In both cases it turn out that there exists a critical ratio $\gamma^*$ where the first excited state changes degeneracy, and then the value of QSL. For even $N$:
\begin{equation}
        \begin{aligned}
        \tau_{QSL} = \begin{cases}
        \displaystyle \frac{\pi}{4J} & \gamma \geq \gamma^* \\[8pt]
        \displaystyle\frac{\pi/2}{J(1-\cos\frac{2\pi}{N}) + \gamma(1-\cos\frac{4\pi}{N})} & \gamma < \gamma^*,
    \end{cases}
    \end{aligned}
    \quad \quad \gamma^* =\, J\,\frac{1+\cos\frac{2\pi}{N}}{1-\cos\frac{4\pi}{N}}
    \label{eq:qsl_non_chiral_even}
\end{equation}
while the state  has decomposition 
\begin{equation}
|\psi_{s} \rangle = 
    \begin{cases}
    \displaystyle \frac{1}{\sqrt{2N}}\sum_{j=1}^N \left[1+(-1)^j\right] |j\rangle & \text{if } \gamma \geq \gamma^*\\[8pt]
    \displaystyle \frac{1}{\sqrt{2N}}\sum_{j=1}^N \left(1+\sqrt{2}\cos\frac{2\pi j}{N}\right) |j\rangle & \text{if}  \gamma < \gamma^*.
    \end{cases}
    \label{eq:opt_sate_non_chiral_even}
\end{equation}
(\ref{eq:qsl_non_chiral_even}) is a continuous function of $\gamma$ that has a lower bound below which one cannot go, and which is the same for any number of sites.
In FIG.\ref{fig:non_chiral_qsl_C2_even} a reduced function $\tau = \tau_{QSL} \cdot4J/\pi$ is shown in terms of the ratio $\gamma/J$. We can see that for the reasonable region $\gamma <J$ only small graphs, $N=4,6$, can reach the constant global minimum of $\tau_{QSL}$. The overall view of the graph is reasonable: by increasing the rate $\gamma$, transitions to seconds-neighbors are more likely and the orthogonal state can be reached more quickly. Note also that the first expression in (\ref{eq:opt_sate_non_chiral_even}) is rather interesting, it tells us that under the prescription that the rate $\gamma$ is grater that the critical value, a uniform superposition of even localized sites is the simplest saturating one. 

Similar results hold for odd $N$, the main difference is that we do not have the lower bound of the QSL, it simply vanishes as $\gamma/J \rightarrow \infty$:
\begin{equation}
        \begin{aligned}
        \tau_{QSL} = \begin{cases}
        \displaystyle \frac{\pi/2}{J(1+\cos\frac{\pi}{N})+\gamma(1-\cos\frac{2\pi}{N}) } & \text{if } \gamma \geq \gamma^*\\[8pt]
        \displaystyle \frac{\pi/2}{J(1 - \cos\frac{2\pi}{N})+\gamma(1-\cos\frac{4\pi}{N} )} & \text{if }  \gamma < \gamma^*,
    \end{cases}
    \end{aligned}
    \quad \quad \gamma^* =J\frac{\cos\frac{\pi}{N}+\cos\frac{2\pi}{N}}{\cos\frac{2\pi}{N}-\cos\frac{4\pi}{N}}
    \label{eq:qsl_non_chiral_odd}
\end{equation}
and
\begin{equation}
|\psi_{s} \rangle = 
    \begin{cases}
    \displaystyle \frac{1}{\sqrt{2N}}\sum_{j=1}^N \left[1+(-1)^j\sqrt{2}\cos\frac{\pi j}{N}\right] |j\rangle & \text{if } \gamma \geq \gamma^*\\[8pt]
    \displaystyle \frac{1}{\sqrt{2N}}\sum_{j=1}^N \left(1+\sqrt{2}\cos\frac{2\pi j}{N}\right) |j\rangle & \text{if }  \gamma < \gamma^*.
    \end{cases}
\end{equation}

\subsubsection{Weak Chirality in $C^2_N$ graphs}
\label{subsec:weak_chirality}
\begin{figure}
    \centering
    \includegraphics[width=1\linewidth]{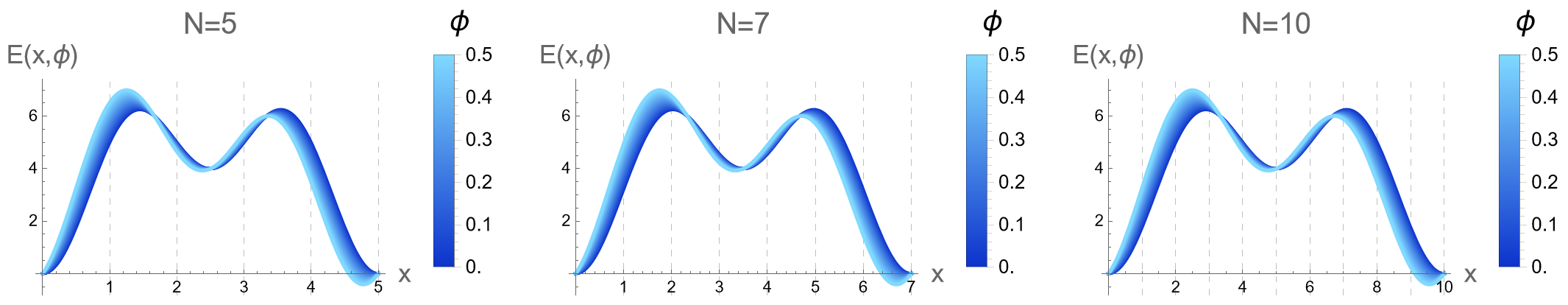}
    \caption{Weak chirality eigenvalues in $C^2_N(\phi,\phi)$ graphs with $N=5,7,10$ sites. The spectrum index $m$ has been promoted to a continuous variable $x$, $E_m(\phi)\rightarrow E(x,\phi)$. It can be seen how the chiral parameter breaks the original symmetry of the function and makes $E(N-1,\phi ) < E(N/2,\phi),E(1,\phi)$. All functions are evaluated for $J=1$. }
    \label{fig:weak_chirality_levels}
\end{figure}

\begin{figure}
    \centering
    \includegraphics[width=0.75\linewidth]{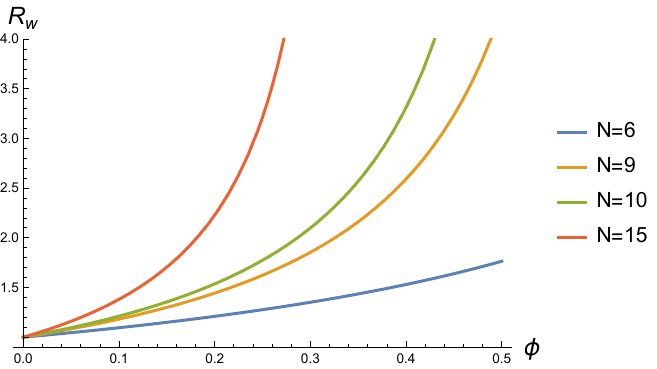}
    \caption{Ratio $R_W$ of the weak chiral QSL (\ref{eq:qsl_weak_chirality}) over the non-chiral one (\ref{eq:qsl_non_chiral_even})-(\ref{eq:qsl_non_chiral_odd}) (with $\gamma=J$) as function of the chiral parameter, in $C_N^2$ graphs with $N=6,9,10,15$ sites. Small value of $\phi$ generally increase the simplest saturating state QSL.}
    \label{fig:weak_chirality_ratio}
\end{figure}

Now we consider a system of the form (\ref{eq:H_2nn}) but with the requirement $\phi_1\approx \phi_2 \ll 1$ such that we can expand the eigenvalues
\begin{equation}
    E_m \approx d-2J \left(\cos\frac{2\pi m}{N} - \phi\sin\frac{2\pi m}{N} +\cos\frac{4\pi m}{N}- \phi\sin\frac{4\pi m}{N} + O(\phi^2)\right).
\end{equation}
Basically this allow us to consider the non-chiral terms as the relevant ones for the ordering. The effect of chirality in this system is breaking the spectrum degeneracy. In FIG. \ref{fig:weak_chirality_levels} it is shown this effect for different graphs and its clear how the ground-state is $m=N$ while the first exited one is $m=N-1$. The resulting unique bound is 
\begin{equation}
    \tau_{QSL}=\frac{\pi}{4J\left[1-(\cos3\pi/N + \phi \sin3\pi /N)\cos\pi/N\right]}
    \label{eq:qsl_weak_chirality}
\end{equation}
with corresponding state
\begin{equation}
    |\psi_{s} \rangle = \sqrt{\frac{2}{N}}\sum_{j=1}^Ne^{i\frac{\pi}{N}j}\cos\frac{\pi j}{N}|j\rangle.
\end{equation}
As shown in FIG.\ref{fig:weak_chirality_ratio}, generally small chirality increases the QSL.

\section{Conclusions}
\label{sec:conclusions}
Given a CQW on a circulant graph, chirality significantly influences the bounds of an initial state's evolution only if it is in a superposition of nearby localized states. The coherence terms of this superposition are the ones that couple directly to chirality. Beyond this consideration, even for the simplest graphs, it is difficult to determine which sets of states possess the lowest Speed Limit, given a network and its parameters. However, thanks to the general expression (\ref{eq:qsl_general}), the reverse is now always possible: one can determine the chiral dependencies of the QSL for any given input state. For example, we know that for most search algorithms or transport problems based on the evolution of a localized state, QSL has a minimal dependence on chiral phases, primarily due to the shift in the ground-state energy, regardless of the circulant graph type.
however, whether the Speed Limit does not depend on chirality does not  imply that there is no optimization to be performed for these states. Indeed—with the exception of ring graphs—chirality influences the dynamics of localized states, and we can tune the parameters so that the orthogonalization time is as close as possible to the QSL. This is the meaning of the saturating fidelity function, which we introduced for $C^2_N$ graphs but which can be applied to arbitrary configurations and initial states.

The search for the simplest saturating states can be particularly important in applications of QWs, not because the QSL of this state is minimal (compared to the whole set of states in the Hilbert space), but rather because we know that it will saturate its bound for sure. We have provided the explicit form and the bound of this state for characteristic values of chiral phases. They are linked to a problem concerning the ordering of energy levels for circulant graphs, something worth addressing analytically, wherever possible, as demonstrated by the identification of stable/unstable minima in chiral rings.  In this sense, the reduction property for circulant graphs is useful when we do not need to work with an arbitrary number of nodes, something true also to the analytical evaluation of the  saturating fidelity function. 

Finally, for concrete implementations of circulating graphs, it can be useful to characterize a probe state for the system's chirality that turns out to be a saturating one, within the two-dimensional sub-dynamics it is able to explore.

\begin{acknowledgments}
The authors acknowledge fruitful discussions with Gabriele Fazio on quantum speed limits, Edoardo Ferretti for insight on Krylov spaces and chirality, and Claudia Benedetti on the chiral current.
\end{acknowledgments}

\appendix

\section{Derivation of the General QSL}
\label{app:derivation}
Here we explicitly evaluate the mean value (\ref{eq:mean_H}) and the variance (\ref{eq:var_H}) given a general state $|\xi\rangle=\sum_jc_j|j\rangle$. The first is
\begin{equation}
    \langle H\rangle_{\xi} = \sum_{m,j,k = 1}^Nc_k^*c_jE_m\langle k|\boldsymbol{\Psi}^{(m)}\rangle \langle \boldsymbol{\Psi}^{(m)}|j\rangle = \sum_{j,k = 1}^N\frac{c_k^*c_j}{N}\sum_{m=1}^Ne^{-i\frac{2\pi m}{N}(k-j)} E_m
    \label{eq:appendix1_formal_mean_H}
\end{equation}
or with explicit eigenvalues 
\begin{equation}
    \langle H\rangle_{\xi} =\sum_{j,k = 1}^N\frac{c_k^*c_j}{N}\sum_{m=1}^Ne^{-i\frac{2\pi m}{N}(k-j)} \left[d-\sum_{l=1}^s2J\cos \left(\frac{2\pi m l}{N} + \phi_l \right)\right].
    \label{eq:appendix1_mean_H}
\end{equation}
We can give a cleaner analytical form to this mean value by writing the cosine as a sum of exponentials and with the following proposition
\begin{proposition} \label{prop:appendix1}
Given a system with periodic boundary condition $|N+1\rangle = |1\rangle$ such that also for the coefficients $\{c_j\}$ of a decomposition $c_{N+1}=c_1$, the following equality holds
\begin{equation}
    \frac{1}{N}\sum_{j,k,m=1}^N c^*_k c_j  e^{-i \frac{2\pi m }{N}(k-j\pm l)} = \sum_{j=1}^N c^*_{j\mp l} c_j.
    \label{eq:appendix1_prop}
\end{equation}
\end{proposition}
The (\ref{eq:appendix1_mean_H}) than read
\begin{equation}
     \langle H\rangle_{\xi} = d - J\sum_{l=1}^s\left(e^{i\phi_l}\sum_{j=1}^Nc^*_{j+l}c_j + e^{-i\phi_l}\sum_{j=1}^Nc^*_{j-l}c_j\right),
\end{equation}
where in the second sum we can perform a change of variable $j-l \rightarrow j$ and use the periodicity of coefficient to obtain $\sum_{j=1}^N c^*_jc_{j+l}$. Clearly, the second therm is now the complex conjugate of the first and we can write 
\begin{equation}
    \langle H\rangle_{\xi} = d - 2J \Re{\left[\sum_{l=1}^s e^{i\phi_l}S_l\right]} \quad \text{with} \quad S_l\equiv \sum_j c^*_{j+l}c_j.
\end{equation}

For the variance we also need to evaluate the term $\langle H^2\rangle_{\xi}$, basically squaring the eigenvalue $E_m$ in (\ref{eq:appendix1_formal_mean_H}). This leads to three terms
\[
 E^2_m =
\underbrace{d^2}_{\mathrm{I}}
-
\underbrace{4dJ\sum_{l=1}^s\cos \left(\frac{2\pi m l}{N} + \phi_l \right)}_{\mathrm{II}}
+
\underbrace{4J^2\sum_{l,t=1}^s\cos \left(\frac{2\pi m l}{N} + \phi_l \right)\cos \left(\frac{2\pi m t}{N} + \phi_t \right)}_{\mathrm{III}}.
\]
Since $I$ and $II$ are almost the same terms that appear in (\ref{eq:appendix1_mean_H}), we can recycle the evaluation, in particular we notice that 
\begin{equation}
    \sum_{j,k = 1}^N\frac{c_k^*c_j}{N}\sum_{m=1}^Ne^{-i\frac{2\pi m}{N}(k-j)} \left[I+II\right] = 2d\langle H \rangle_{\xi}-d^2 = d^2-4dJ \Re{\left[\sum_{l=1}^s e^{i\phi_l}S_l\right]}.
\end{equation}
While explicitly expand the cosine as exponential in the third term result in 
\begin{align}
    \sum_{j,k = 1}^N\frac{c_k^*c_j}{N}\sum_{m=1}^Ne^{-i\frac{2\pi m}{N}(k-j)} \left[III\right] &= 2J^2\Re{\left[\sum_{l,t=1}^s e^{i(\phi_t+\phi_l)}T^+_{l,t} + \sum_{l,t=1}^s e^{i(\phi_t-\phi_l)}T_{l,t}^-\right]}  \\  T^{\pm}_{l,t}&\equiv \sum_{j=1}^Nc^*_{j+t\pm l}c_j.
\end{align}
The total dispersion in energy $\sqrt{\langle H^2 \rangle_{\xi}-\langle H \rangle_{\xi}^2}$ than is exactly (\ref{eq:var_H}).

\section{Rendering Chirality}
\label{app:chiral_current}
The role of chiral phases in these types of discrete systems is generally attributed to a magnetic field, or at least, to a magnetic-like field \cite{frigerio_olivares_paris}-\cite{frigerio_paris_swift}-\cite{razzoli_paris_bordone}. For example, given a chiral quantum walk on a 2D infinite lattice and taking the proper limit of vanishing lattice spacing \cite{Tesi_Frigerio}, one gets the 2D continuous motion of a quantum particle coupled with a magnetic field. Here we provide a further clue in support of this idea, showing how the generalized force related to chiral parameter in a CQW on a ring is, in fact, a current. 

In the most general case, a current must be that object that satisfy a continuity equation \cite{Imparato_current}
\begin{equation}
    \frac{d \hat{n}_j}{dt} =\sum_{k\not = j}\hat{J}_{k\rightarrow j},
    \label{eq:appendix2_continuity_eq}
\end{equation}
where $\hat{n}_j$ is a density matrix in Heisenberg's picture and we have a discretized version of divergence. The general operator which satisfy eq. (\ref{eq:appendix2_continuity_eq}) is 
\begin{equation}
    \hat{J}_{k\rightarrow k'} = \frac{1}{2}\left\{\hat{n}_k, \frac{d \hat{n}_{k'}}{dt}\right\}-\frac{1}{2}\left\{\hat{n}_{k'}, \frac{d \hat{n}_k}{dt}\right\},
    \label{eq:appendix2_general_current}
\end{equation}
since $\sum_j \hat{n}_j = \mathbb{I}$ holds at all times.
We know the evolution of Heisenberg operators $d\hat{n}_j/dt = i[H,\hat{n}_j]$, such that the general local current (\ref{eq:appendix2_general_current}) becomes
\begin{equation}
    \hat{J}_{k\rightarrow k'} = i(\hat{n}_k H \hat{n}_{k'} - \hat{n}_{k'} H \hat{n}_k ).
\end{equation}
At $t=0$ and with the ring Hamiltonian (\ref{eq:H_ring}) we have our Schrödinger Local Current operator 
\begin{equation}
    \hat{J}_{j\rightarrow j+1}=i J \left(e^{i\phi}|j+1\rangle \langle j|-e^{-i\phi}|j\rangle \langle j+1|\right).
    \label{eq:appendix2_chiral_current}
\end{equation}
Taking a global operator as $\hat{I}=\sum_j\hat{J}_{j\rightarrow j+1}$ and the eigenvectors $|\Psi^m\rangle$ of $H$, it is easy to verify that
\begin{equation}
    \langle \hat{I}\rangle_{\Psi^m}=-\frac{d E_m}{d\phi}=-\langle\frac{dH}{d\phi}\rangle_{\Psi^m},
\end{equation}
where the last is the Hellmann-Feynman theorem. Therefore, if the generalized force associated to the chiral parameter is a current, it is reasonable to think that it represents a magnetic/magnetic-like flux.

\section{Saturating Fidelity of the Square}
\begin{figure}
    \centering
    \includegraphics[width=0.7\linewidth]{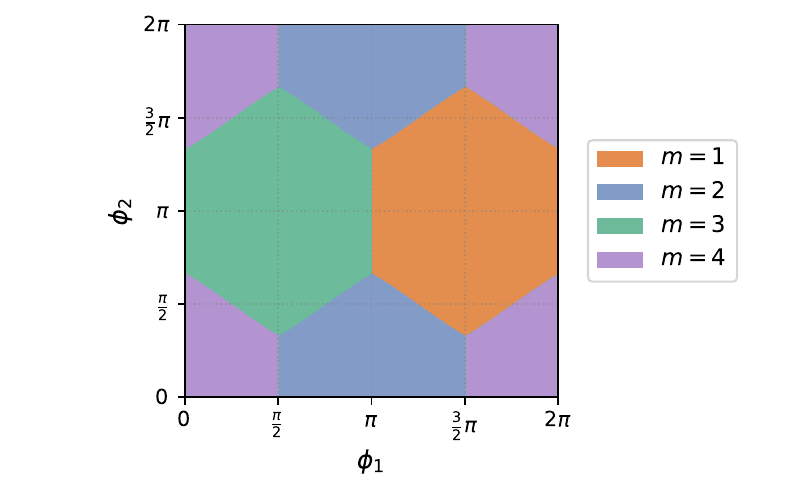}
    \caption{Visualization of the regions of parameter space where each of the four eigenvalues $E_m,$ $m=1,2,3,4$ of the complete chiral square becomes the smallest. Eigenvalues evaluated for $J=1$.}
    \label{fig:Emin_C2N4}
\end{figure}

We can explicitly see how to evaluate the function (\ref{eq:fidelity}) for the localized state in the $C^2_4(\phi_1,\phi_2)$ graph. First we have to order the eigenvalues: defining three new variables $\{x,y,z\}$, with the constraint $x^2+y^2=1$ as
\begin{equation}
\begin{cases}
\displaystyle x\equiv\cos\phi_1\\
\displaystyle y\equiv\sin\phi_1\\
\displaystyle z\equiv\cos\phi_2
\end{cases}
\end{equation}
the four eigenvalues (\ref{eq:eigenvalues}) with $s=2$ and $N=4$ become
\begin{equation}
    \begin{cases}
        \displaystyle E_1 = 2(z+y)\\
        \displaystyle E_2 = 2(x-z)\\
        \displaystyle E_3 = 2(z-y)\\
        \displaystyle E_4 = -2(x+y),
        \label{eq:appendix3_eigenvalues_set}
\end{cases}
\end{equation}
for which it is very easy to explicitly write the conditions on the parameter space that make one of the four the smallest. These are represented in FIG.\ref{fig:Emin_C2N4}. The time evolution is also easily evaluated with the spectrum, being a sum of four terms
\begin{equation}
    |\langle j |j(t)\rangle|^2=|\frac{1}{4}\sum_{m=1}^4e^{iE_mt}|^2=\frac{1}{4}+\frac{1}{4}\cos(4tx)+\frac{1}{4}\cos(2tx)\cos(4tz)\cos(2ty)+\frac{1}{4}\cos(4ty).
\end{equation}
from which we extract the fidelity function $F_S(|j\rangle)=1-|\langle j |j(\tau_{QSL})\rangle|^2$ with $\tau_{QSL}=\pi/4$ or $\pi/(2|E_{I}|)$ based on the set of chiral phases (\ref{eq:appendix3_eigenvalues_set}). When QSL is the MT bound, given a symmetric state $|S_j\rangle$ of the form (\ref{eq:simm_S_states}) in a $mN$ graph, its fidelity function will be exactly the same as the state $|j\rangle$ in the complete square, $F_{MT}(|S_j\rangle)=F_{MT}(|j\rangle)$. The same is true for the ML bound only if we choose a set of chiral parameters such that $E_{GS}^{C_{4m}}=E_{GS}^{C_{4}}$.
\label{app:Optimality Fidelity}

\bibliography{Reference}

\end{document}